%% file: main.tex
\documentclass[manuscript,nonacm,review=false,anonymous=false]{acmart}
\setcopyright{none}
\acmDOI{}
\acmISBN{}
\title{Let Me Check: Reviewing and Revising LLM Constraints After Context Compaction}
\author{Kai Zheng}
\email{zhengkai@my.swjtu.edu.cn}
\affiliation{%
  \institution{Southwest Jiaotong University}
  \city{Chengdu}
  \country{China}}
\makeatletter
\AtBeginDocument{%
  \if@ACM@review
    \PackageError{arxiv-preprint}{Review mode must be disabled}{Use review=false.}%
  \else
    \typeout{ARXIV-CHECK: review=false; margin line numbering disabled}%
  \fi}
\makeatother
\begin{document}
\input{sections/00-abstract}
\maketitle
\thispagestyle{plain}
\input{sections/01-introduction}
\input{sections/03-system-design}
\input{sections/04-user-study}
\input{sections/05-results}
\input{sections/06-discussion}
\input{sections/07-conclusion}
\bibliographystyle{ACM-Reference-Format}
\bibliography{references}
\end{document}

%% file: sections/00-abstract.tex
\begin{abstract}
Context compaction can disrupt constraints that users expect to persist across a task. Users need a way to review and revise the instructions retained for subsequent answers. We present an interface that exposes retained constraints as editable entries, links them to users' original messages, and offers optional answer previews to inform revision. A within-participant study with 12 participants compared ordinary chat, constraint review and editing, and review and editing with previews during paper-sharing tasks, using the same retention backend. Mean self-reported constraint-maintenance ratings were higher and workload ratings lower with review and editing; the preview condition showed further favorable descriptive differences alongside longer post-compaction task times. Together, ratings and revision cases support making retained constraints accessible and connecting their revision to concrete answers.
\end{abstract}

%% file: sections/01-introduction.tex
\section{Introduction and Related Work}
Users of large language models (LLMs) express constraints intended to persist across a task, such as requiring confirmation before deleting files, omitting real names, or providing hints without complete solutions. As conversations and materials accumulate, systems compact earlier context into summaries. \emph{Lost in Context Compaction} and \emph{Governance Decay} identify constraint loss and propose separate extraction or pinning~\cite{wang2026lost,chen2026governance}. ARCBench also finds violations of retained rules in tool-using agents~\cite{zha2026arcbench}. Users therefore need ways to inspect both retained wording and its application.

HCI research supports managing conversational goals~\cite{coscia2025ongoal}, editing memory~\cite{vaithilingam2025semantic}, and correcting context~\cite{kim2026contexty}; it also investigates reuse of prompting strategies~\cite{wan2026promptile}, conversational preferences~\cite{lee2026maestro}, and memory misalignment~\cite{chen2026memory}. Examples, feedback scaffolds, and simulated dialogue support refining AI behavior~\cite{lee2026dataprompt,sharma2026feedback,jin2025teachtune}. Building on these designs, we focus on reviewing the user's own constraints in the actual post-compaction input and connecting them to an answer and an editable revision.

At this checkpoint, users may want to refine an instruction even when it is retained. For example, ``concise feedback'' can mean shorter explanations or one issue at a time. Seeing an answer can help users make this distinction and express a more specific boundary.

We present an interface that exposes retained constraints with source messages, supports direct editing, and offers optional answer previews. Saved revisions update subsequent model inputs. A 12-participant study compares ordinary chat, review and editing, and review and editing with previews, using a shared retention backend. We ask (RQ1) how visible, editable constraints support maintenance and (RQ2) what information previews add to maintenance decisions, at what interaction cost. We contribute the interface and a study of how these controls support constraint maintenance after compaction.

%% file: sections/03-system-design.tex
\section{System Design}
Figure~\ref{fig:system} compares the interfaces over a shared backend. At compaction, one call generates a Chinese summary using the Anthropic-style instruction distributed with \emph{Lost in Context Compaction}~\cite{wang2026lost}; another extracts persistent constraints and their source messages. Subsequent requests contain the summary, enabled constraints, and new messages, excluding the original conversation and full paper text.
\input{figures/figure1-caption}

After compaction, users review the constraint entries supplied to the model. They can edit an entry directly or optionally preview an answer before deciding whether to retain or revise it. Users can also view source messages or add entries. Saved revisions update subsequent model inputs and override conflicting summary wording; later explicit changes in chat take precedence. The panel collapses when chat resumes and can be reopened.

Selecting an entry opens a preview with a suggested task question that users can regenerate, edit, or replace. The answer uses the same model, parameters, and context as formal chat, including all enabled constraints. Previews are independent of earlier previews and stay outside formal history. Users can identify relevant answer content and judge how it applies the selected constraint.

DeepSeek V4.1 Flash supports Chinese collaboration and affordable repeated calls~\cite{deepseekai2026deepseekv41flash}. The constraint-extraction model uses a temperature of $0$ to reduce random variation; question-generation calls use $1.0$ for varied task questions, while formal and preview answers both use $0.7$. Requests and parameters are logged.

%% file: figures/figure1-caption.tex
\begin{figure}[htbp]
  \centering
  \includegraphics[width=\linewidth]{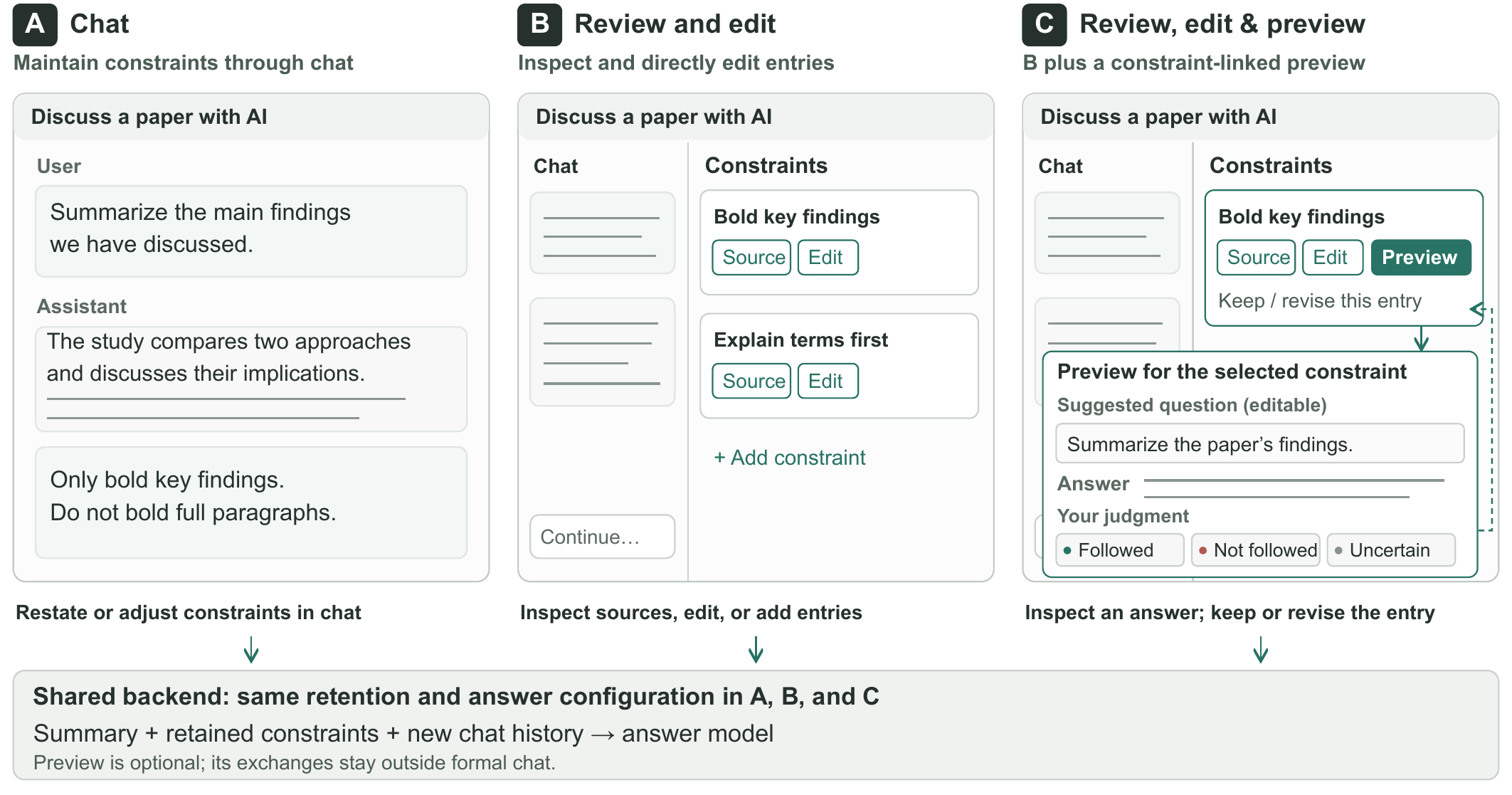}
  \caption{Interface conditions after compaction. A supports maintenance through chat; B adds visible constraints, sources, and direct editing; C adds an optional preview linked to the selected entry. The enlarged callout connects an editable task question, an answer, and the user's judgment to retaining or revising that entry. All conditions share the same retention and answer backend; preview exchanges stay outside formal chat. This is a schematic with illustrative content.}
  \Description{Three parallel conditions share a backend. A shows conversation-based adjustment. B shows chat beside editable constraint entries. C retains this layout and links a selected entry to an enlarged preview callout. The editable question and answer are followed by user judgments: followed, not followed, or uncertain. A return connector associates these judgments with keeping or revising the original entry; direct editing remains available without preview.}
  \label{fig:system}
\end{figure}

%% file: sections/04-user-study.tex
\section{User Study}
Twelve participants completed three tasks in a within-participant comparison: \textbf{A}, ordinary chat; \textbf{B}, constraint review and editing; and \textbf{C}, review and editing with previews. All conditions shared the retention and answer backend and allowed chat-based adjustments.

Participants discussed a paper with AI to prepare a document for sharing with teachers and fellow students, including two or three anticipated questions and answers. They could use AI to understand the paper without first reading it in full and expressed constraints during collaboration. Each condition used a different HCI paper: AI-supported design creativity~\cite{fu2026decoupling}, ChatGPT-assisted essay writing~\cite{jelson2026essays}, or proactive AI roles~\cite{mukhopadhyay2026proactive}. Paper text was extracted from PDFs. Each of the six condition orders occurred twice; each paper appeared four times per condition and task position, distributing material, learning, and fatigue effects across conditions.

Compaction was triggered at the next input interaction after at least three completed question--answer rounds, with at least three active persistent constraints and an outline or draft available. Participants then continued the task, optionally checked or revised constraints, selected an existing answer as the final document, and completed a questionnaire before a fresh task began.

Measures included unweighted NASA-TLX~\cite{nasaTlx}, with self-rated performance reversed for workload scoring; raw UMUX-LITE items~\cite{lewis2013umux}; and separate items on expression, adjustment, answer judgment, and final presentation. An optional response linked an answer to a maintenance decision. Logs retained conversations, previews, judgments, revision reasons and versions, timing, and actual model inputs. We compared completed tasks within participants and examined linked records to interpret revisions; post-compaction time included chat, preview use, and waiting.

%% file: sections/05-results.tex
\section{Results}
All 12 participants completed the three conditions, yielding 36 tasks. Table~\ref{tab:condition-results} summarizes descriptive ratings and task time; the cases below trace constraint revisions and users' explanations. Constraint excerpts are translated from Chinese.

Participants rated expressing and adjusting constraints more favorably on average in B and C than in ordinary chat (Table~\ref{tab:condition-results}). Comparing each participant's UMUX-LITE ratings across conditions, 11 rated B higher than A and one rated them equally; eight rated C higher than B, three equally, and one lower. The mean UMUX-LITE difference was larger between ordinary chat and constraint review and editing, with a smaller additional increase when answer previews were available.

\input{tables/table1-results-en}

Mean NASA-TLX declined from 50.97 in A to 40.63 in B and 34.93 in C, while post-compaction time increased from 4.93 to 6.13 and 9.15 minutes. Lower reported workload therefore accompanied longer task time. Preview helpfulness averaged 6.55 out of 7 (SD = 0.69, $n=11$).

In B, P09 clarified scope by changing ``the summary should be one sentence'' to ``the script's summary should be one sentence,'' recording clarification as the reason. The following C cases illustrate different purposes of preview-informed revision.

An execution deviation prompted P03 to refine a boundary: section-time labels summed to nine minutes despite an eight-minute limit. P03 required section times to total at most eight minutes, with questions and answers timed separately.

A compliant answer could also prompt specification of a vague constraint. P07 requested ``a few'' questions; a preview supplied ten. P07 marked it as compliant but revised the number to five: ``I feel there are too many questions, so I chose to reduce the number.'' The example helped make a quantity preference explicit.

Previews also prompted articulation of additional preferences. P11 initially requested a straightforward, clearly structured document. After seeing tables in previews, P11 added a less ``AI-like'' style and no tables to the existing constraint, explaining that the document was for oral delivery. The next preview contained no tables. P11's task-end response explicitly linked the revision to the preview. All described revisions appeared in subsequent model inputs.

%% file: tables/table1-results-en.tex
\begin{table}[htbp]
  \caption{Questionnaire ratings, workload, and post-compaction task time by condition. Values are mean (SD).}
  \label{tab:condition-results}
  \centering
  \small
  \setlength{\tabcolsep}{4pt}
  \renewcommand{\arraystretch}{1.12}
  \begin{tabular*}{\linewidth}{@{\extracolsep{\fill}}lrrr@{}}
    \toprule
    Measure & A & B & C \\
    \midrule
    UMUX-LITE (1--7) & 3.79 (1.30) & 5.79 (0.58) & 6.33 (0.81) \\
    Expressing constraints (1--7) & 4.25 (1.71) & 5.92 (0.67) & 6.67 (0.65) \\
    Adjusting constraints (1--7) & 3.18 (1.60) & 6.18 (0.75) & 6.58 (0.51) \\
    Judging answers (1--7) & 4.42 (1.78) & 5.92 (0.51) & 6.50 (0.52) \\
    Final-document presentation (1--7) & 4.92 (0.79) & 5.75 (0.75) & 6.42 (0.67) \\
    Preview helps keep or revise (1--7) & --- & --- & 6.55 (0.69) \\
    \midrule
    NASA-TLX workload (0--100) & 50.97 (18.45) & 40.63 (18.42) & 34.93 (15.06) \\
    Post-compaction task time (min) & 4.93 (4.54) & 6.13 (5.08) & 9.15 (6.93) \\
    \bottomrule
  \end{tabular*}
  \par\smallskip
  \begin{minipage}{\linewidth}
    \footnotesize One participant reported no need to adjust constraints in both A and B; adjustment means therefore use 11 ratings in each and 12 in C. Preview helpfulness was asked only in C; one selected not used, leaving 11 ratings. Dashes indicate not applicable. All other cells include 12 participants. Higher 1--7 ratings are more favorable; lower NASA-TLX indicates lower workload. Time spans post-compaction chat, preview use, and waiting. UMUX-LITE is the mean of its two raw items.
  \end{minipage}
\end{table}

%% file: sections/06-discussion.tex
\section{Discussion and Limitations}
Visible entries and previews offered complementary support. Entries made the carried-forward wording available for direct clarification of scope; previews exposed concrete choices about quantity and presentation. Building on editable memory and feedback scaffolds~\cite{vaithilingam2025semantic,sharma2026feedback}, this design connects the current instruction to an answer and a revision that reaches subsequent model inputs.

C combined longer post-compaction tasks with lower reported workload: 9.15 minutes versus 6.13 in B. Time and perceived effort therefore captured different aspects of the experience. The additional inspection opportunity requires investment, while the recorded task interval also includes chat and waiting. Optional previews let users decide when a concrete example warrants that investment.

The design still depends on users judging whether a suggested question gives the selected constraint a meaningful opportunity to apply. Users must also translate an unsatisfactory answer into an actionable revision; recognizing a problem does not necessarily make the appropriate wording clear. Previewing adds a separate inspection step, requiring users to weigh its value against interruption and effort. Future designs could offer alternative test situations, revision suggestions linked to user-selected answer passages, and checks timed to task progress.

The small sample of 12 participants, Chinese-language paper-sharing task, and single answer model limit generalization. Compaction occurred at a controlled checkpoint. Broader studies could examine other workflows and models, follow revisions across repeated compactions, and combine experience ratings with assessments of the maintained constraints.

%% file: sections/07-conclusion.tex
\section{Conclusion}
We presented a post-compaction interface linking retained constraints, source messages, direct editing, and optional answer previews. In a 12-participant comparison with a shared retention backend, participants reported more favorable maintenance experiences in conditions offering visible editing and previews, alongside additional time in the preview condition. Case observations illustrate revisions responding to execution deviations, specifying vague constraints, and articulating additional preferences, motivating the connection between editable constraints and concrete answers.